\documentclass[conference]{IEEEtran}
\usepackage{cite}
\usepackage{amsmath,amssymb,bm}
\usepackage{amsthm}
\theoremstyle{definition}
\newtheorem{problem}{Problem}
\usepackage{graphicx}
\usepackage[table]{xcolor}
\usepackage{booktabs}
\AddToHook{env/figure/begin}{\setlength{\abovecaptionskip}{-3pt}}
\usepackage[hidelinks]{hyperref}
\usepackage{orcidlink}
\newcommand{\LN}{\operatorname{LN}}
\newcommand{\Att}{\operatorname{Att}}
\newcommand{\sinc}{\operatorname{sinc}}
\newcommand{\relu}{\operatorname{ReLU}}
\definecolor{ProposedShade}{RGB}{235,241,249}
\definecolor{BestText}{RGB}{190,30,45}
\definecolor{SecondText}{RGB}{30,70,160}
\newcommand{\BestValue}[1]{\textcolor{BestText}{\textbf{#1}}}
\newcommand{\SecondValue}[1]{\textcolor{SecondText}{\underline{#1}}}
\newcommand{\GainValue}[1]{\textcolor{BestText}{#1}}
\begin{document}
\raggedbottom
\title{RMAngle: Physics-Informed Learning for Angular Radio Map Construction and Beam Management}
\author{
\IEEEauthorblockN{
Jiazhen Tan\,\textsuperscript{}\IEEEauthorrefmark{1},
Xiucheng Wang\,\textsuperscript{}\IEEEauthorrefmark{2},
Xiaoyu Li\IEEEauthorrefmark{2},
Kailong Wang\,\textsuperscript{}\IEEEauthorrefmark{2},
Chen Gong\,\textsuperscript{}\IEEEauthorrefmark{2},
Yue Zhang\,\textsuperscript{}\IEEEauthorrefmark{2},
Nan Cheng\textsuperscript{$\star$}\,\textsuperscript{}\IEEEauthorrefmark{2}
}

\IEEEauthorblockA{
\IEEEauthorrefmark{1}School of Electronic Engineering, Xidian University, Xi'an 710071, China\\
\IEEEauthorrefmark{2}School of Telecommunications Engineering, Xidian University, Xi'an 710071, China\\Email: dr.nan.cheng@ieee.org\quad
}
}
\maketitle
\begin{abstract}
Beam alignment in massive multiple-input multiple-output (MIMO) systems requires transmit and receive beams to follow the same propagation component. Exhaustive training searches the product of the codebook sizes, motivating joint direction prediction before probing. We propose RMAngle to select high-power beam pairs from building geometry and endpoint positions through a joint direction-of-departure (DoD) and direction-of-arrival (DoA) angular radio map (RM). Geometry-derived paths provide paired directional cues, but incomplete candidate sets cannot define the full prediction domain. RMAngle therefore uses these candidates to condition angular components whose paired centers move freely over the periodic domain. Their directions determine which geometric features are relevant, and those features refine the component angles and weights through shared recurrent updates. A periodic nonnegative mixture preserves each component's angular association during RM reconstruction, while dominant-region supervision prioritizes high-power directions and retains weaker responses. The resulting RM supports direct pair selection and ranked shortlists for optional probing. Ray-traced evaluations demonstrate accurate direction selection and transfer to unseen maps. Real-world measurements demonstrate substantial beam-alignment gains over a state-of-the-art generative AI method adapted to the same task, with mean received signal strength and signal-to-noise ratio improvements of 11.49 dB and 11.54 dB, respectively.
\end{abstract}


\section{Introduction}
Massive multiple-input multiple-output (MIMO) systems depend on directional beamforming to improve received power and achievable rate~\cite{heath2016overview}. The transmitter and receiver must align with a common strong propagation component, making beam establishment a paired decision. Exhaustive sweeping tests the product of the codebook sizes and increases initial-access and beam-recovery latency~\cite{giordani2019standalone}. Radio maps (RMs) provide location-dependent propagation information for environment-aware beamforming~\cite{wu_environment-aware_2022}. For beam alignment, the required information is the relative strength of complete departure and arrival pairs. Predicting this information from building layouts and endpoint positions gives both endpoints a coordinated initial direction and a ranked set of alternatives for subsequent probing.

\begin{figure}[t]
\centering
\includegraphics[width=.94\columnwidth]{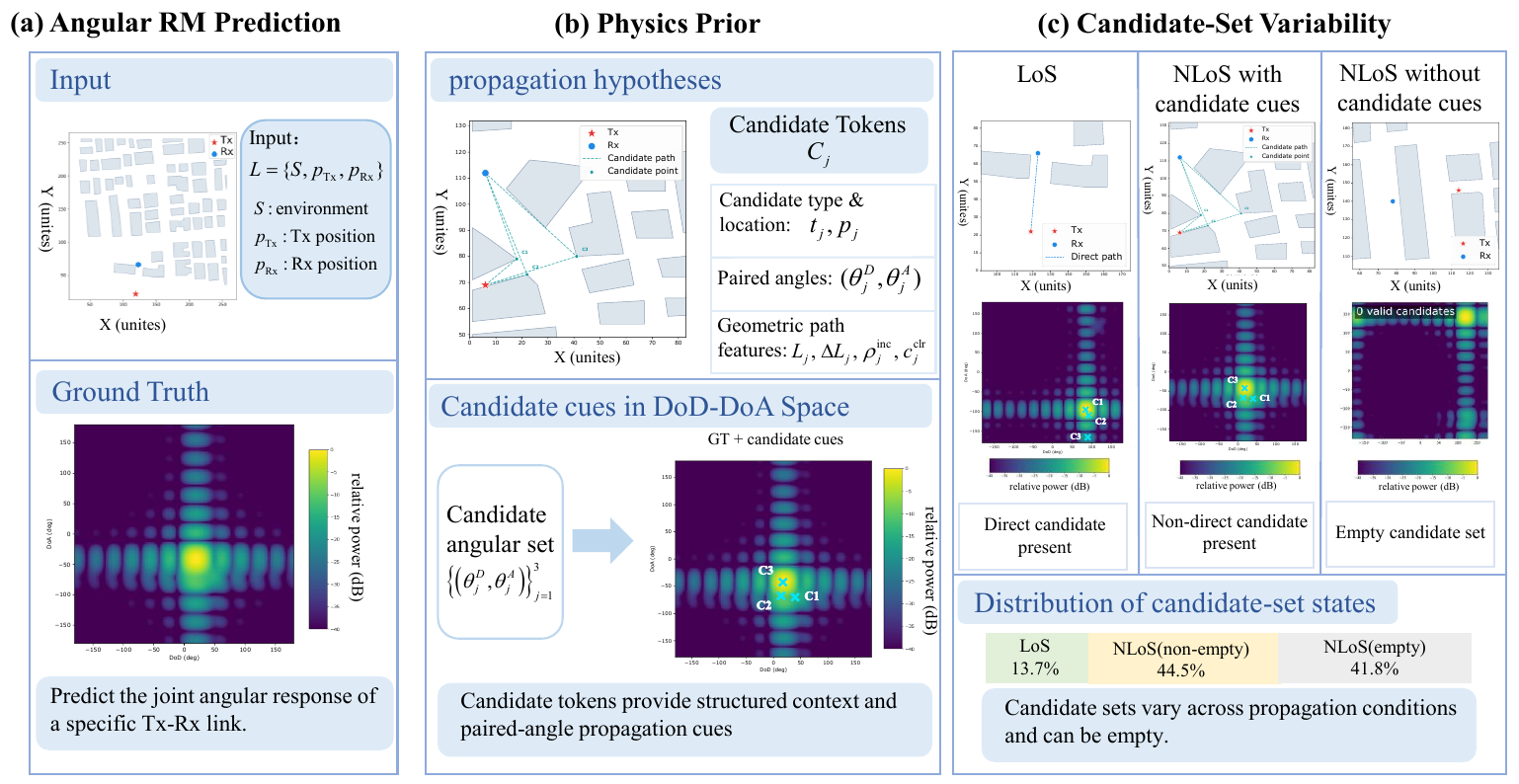}
\caption{Joint angular RM prediction and geometric candidate variability.}
\label{fig:motivation}
\end{figure}

Geometry-based alignment presents two challenges, preserving angular pairing and exploiting incomplete path candidates. Spatial RM methods estimate propagation conditions through environment-conditioned learning~\cite{levie_radiounet_2020}, sparse-measurement reconstruction~\cite{zhang_rme-gan_2022}, generative diffusion~\cite{wang_radiodiff_2024}, flow matching~\cite{jia_radioflow_2025} and physics-informed modeling~\cite{wang2026radiodiffk}. Their spatial power outputs do not directly specify paired directions. Angular-map methods exploit endpoint correlation through sequential prediction~\cite{mo2024angular}, but a first-stage error affects the second prediction. Independent marginal peaks can belong to different propagation components. A joint direction-of-departure (DoD) and direction-of-arrival (DoA) angular RM retains the double-directional association~\cite{steinbauer2001double} needed to rank complete pairs. Geometry supplies direct, single-reflection and visible-corner candidates~\cite{yun2015ray}, whose coverage varies across links and can be empty, as Fig.~\ref{fig:motivation} shows. Confining the RM to these candidates can therefore exclude dominant directions.

Geometric guidance and the prediction domain can be separated. A candidate identifies a physically plausible direction pair, while the building layout provides context for angular structure beyond the enumerated paths. Path candidates can therefore guide paired components whose centers remain free over the periodic domain. As a component moves, its DoD and DoA identify different walls, corners and endpoint bearings as relevant. Those features then inform its next angle and power estimates. Updating components together with their supporting geometric features makes the context responsive to the current angular hypotheses. Reconstructing the RM from matched component pairs carries the departure--arrival association through to the final selection surface.

RMAngle realizes this reciprocal inference to select beam pairs from geometry alone. A shared recurrent transition~\cite{dehghani2019universal} uses the current components to update building-graph features, then refines component angles and weights from the refreshed context. The global geometric view and direction-dependent feature retrieval connect each hypothesis to its supporting environment. A periodic nonnegative mixture reconstructs the joint RM, and dominant-region supervision emphasizes high-power direction pairs while retaining weaker responses. The RM maximum selects one pair, while ranked bins form a shortlist for optional probing. This common output connects angular reconstruction to both immediate alignment and budgeted search. The main contributions are as follows.

\begin{enumerate}
\item We formulate geometry-only construction of a per-link joint DoD--DoA angular RM that retains angular pairing and relative power for direct beam pair selection and compact shortlists.
\item We design a recurrent model that refines paired angular components and their supporting geometric features together. Candidate guidance directs freely positioned centers, and periodic nonnegative reconstruction preserves their angular association in the output RM.
\item We evaluate angular accuracy, conditioning, refinement, unseen-map transfer and ranked search, and validate the predicted directions through real-world antenna alignment. Relative to RadioDiff adapted to the same task, RMAngle reduces mean joint peak-angle error by 48.8\% on test links and 43.6\% on held-out maps. Across 64 measured links in two obstacle layouts, RMAngle achieves 11.49 dB higher mean received signal strength and 11.54 dB higher mean signal-to-noise ratio than RadioDiff, demonstrating substantial beam-alignment gains in real propagation environments.
\end{enumerate}

\section{System Model and Problem Formulation}
\subsection{Joint Angular Radio Map and Beam Gain}
We consider analog beam pair selection with unit-norm transmit and receive codebooks $\mathcal F=\{\bm f_1,\dots,\bm f_{N_{\mathrm F}}\}$ and $\mathcal V=\{\bm v_1,\dots,\bm v_{N_{\mathrm V}}\}$, without digital precoding or combining. The endpoints employ uniform linear arrays with $N_{\mathrm T}$ and $N_{\mathrm R}$ elements and azimuth responses $\bm a_{\mathrm T}(\theta)\in\mathbb C^{N_{\mathrm T}}$ and $\bm a_{\mathrm R}(\theta)\in\mathbb C^{N_{\mathrm R}}$. Azimuth is discretized into $B$ periodic bins at $\theta_i=-\pi+2\pi i/B$. Rows index DoA and columns index DoD, with DoA pointing from the receiver toward the source or final interaction.

The joint angular RM records noncoherent power for each departure and arrival bin pair. The dataset uses sum-normalized sinc-power kernels on both axes to represent power in mW before beam-gain weighting. For a stored target $G$ in dB, removing the additive floor gives $U_{ij}=\max(10^{G_{ij}/10}-\epsilon_{\mathrm f},0)$. For nonzero $U$, the relative map and its dB representation are
\begin{equation}
P^\star_{ij}=\frac{U_{ij}}{\max_{a,b}U_{ab}},\qquad
R^\star_{ij}=10\log_{10}\max(P^\star_{ij},\epsilon),
\label{eq:target}
\end{equation}
where $\epsilon$ is the relative-power floor and $R^\star$ is clipped to $[-R_{\max},0]$. The predictor observes $\mathcal X=(\mathcal B,\bm x_{\mathrm T},\bm x_{\mathrm R})$, comprising two-dimensional building polygons and endpoint positions. All inference conditions derive from $\mathcal X$, with target RMs and measured paths excluded from the inputs. Modeling distinct angular bins as mutually noncoherent, the power collected by a beam pair is
\begin{equation}
g(\bm f,\bm v)=\sum_{i=0}^{B-1}\sum_{j=0}^{B-1}P^\star_{ij}
\big|\bm v^{\mathsf H}\bm a_{\mathrm R}(\theta_i)\big|^2
\big|\bm a_{\mathrm T}(\theta_j)^{\mathsf H}\bm f\big|^2 .
\label{eq:gain}
\end{equation}
Exhaustive search evaluates $N_{\mathrm F}N_{\mathrm V}$ beam pairs to attain $g^\star=\max_{\bm f\in\mathcal F,\ \bm v\in\mathcal V}g(\bm f,\bm v)$. Peak normalization in~\eqref{eq:target} scales all pair gains by the same positive constant and preserves the maximizer.

\subsection{Problem Formulation}
The predictor $\Phi_{\bm\Theta}$ maps geometry to $\widehat{\bm P}$. Its maximizing bin pair $(\hat i,\hat j)$ uses raster-order tie breaking and induces beams $(\hat{\bm f},\hat{\bm v})$. Two RMs can have identical endpoint marginals while assigning their strongest powers to different bin pairs. The joint surface therefore carries the association required for the alignment decision. We minimize the gain loss relative to $g^\star$.

\begin{problem}
\label{prob:main}
\begin{subequations}
\label{eq:prob}
\begin{align}
\min_{\bm\Theta}\quad & \mathbb E_{\mathcal X}\Big[10\log_{10}\big(g^\star/g(\hat{\bm f},\hat{\bm v})\big)\Big]
\label{eq:prob-obj}\\
\mathrm{s.t.}\quad & \widehat{\bm P}=\Phi_{\bm\Theta}(\mathcal X),
\label{eq:prob-geo}\\
& \widehat P_{ij}\geq0,\quad \max\nolimits_{i,j}\widehat P_{ij}=1,
\label{eq:prob-norm}\\
& (\hat i,\hat j)=\arg\max\nolimits_{i,j}\widehat P_{ij},
\label{eq:prob-sel}\\
& \hat{\bm f}=\arg\max\nolimits_{\bm f\in\mathcal F}
\big|\bm a_{\mathrm T}(\theta_{\hat j})^{\mathsf H}\bm f\big|,
\label{eq:prob-f}\\
& \hat{\bm v}=\arg\max\nolimits_{\bm v\in\mathcal V}
\big|\bm v^{\mathsf H}\bm a_{\mathrm R}(\theta_{\hat i})\big|.
\label{eq:prob-v}
\end{align}
\end{subequations}
\end{problem}

The objective in~\eqref{eq:prob-obj} vanishes when the selected pair attains $g^\star$, directly linking the predicted RM to beam alignment. Geometry-only inputs and peak normalization remove dependence on measured paths and the unknown link-budget scale. Equations~\eqref{eq:prob-sel}--\eqref{eq:prob-v} map the predicted maximum to codebook entries. This separates the learned angular representation from the configured steering vectors, allowing the same prediction to initialize different codebooks. Training uses the differentiable surrogate in Section~\ref{subsec:training} because the selected bin is piecewise constant in $\bm\Theta$. The clipped target gives angular-grid loss $-R^\star_{\hat i\hat j}$, while Section~\ref{sec:results} evaluates uncapped losses from the stored ground-truth RM.

\section{Proposed Method}
RMAngle predicts the paired maximum in~\eqref{eq:prob-sel} by refining geometry-conditioned angular components and reconstructing their joint RM.
\subsection{Geometry and Component Initialization}
\begin{figure}[t]
\centering
\includegraphics[width=.94\columnwidth]{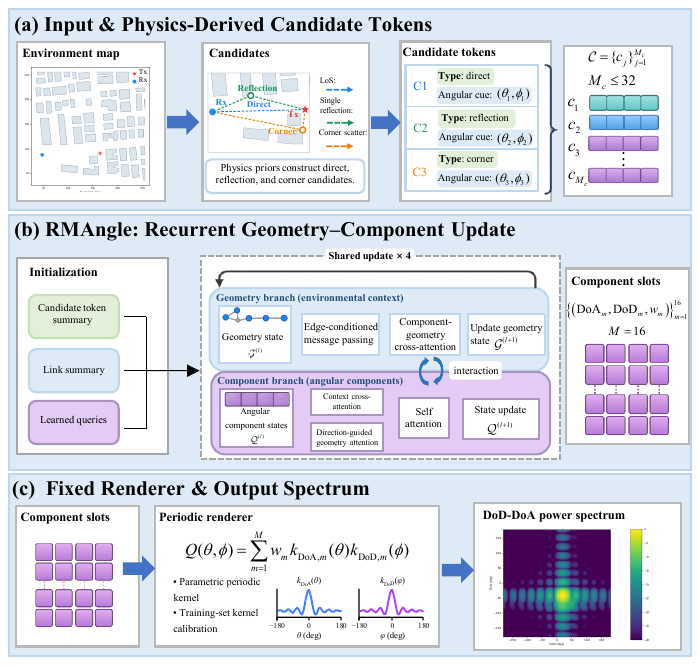}
\caption{Reciprocal geometry--component refinement and RM reconstruction.}
\label{fig:architecture}
\end{figure}

Figure~\ref{fig:architecture} summarizes the model. Walls and corners form a graph with 20-dimensional descriptors for local geometry, endpoint distances, visibility and bearings. Each node has at most 16 neighbors through wall--corner incidence and visibility, with six edge attributes. Up to 32 candidates represent direct propagation, single-wall mirror reflection and visible corners. Direct candidates take priority, followed by deterministic ranking using excess path length, clearance and incidence. Each has 13 geometric attributes and paired angles. Width-$d$ encoders produce geometric features $\bm G^{(0)}$, candidate features $\bm C$ and link embedding $\bm h_{\mathrm L}$ from distance, log-distance, bearing and direct-candidate availability. Empty candidate sets have zero masked summaries, and geometry and link features continue to condition the components. Each of $M=16$ learned queries is initialized as
\begin{equation}
\bm q_m^{(0)}=\bm q_{m,\mathrm{learn}}+
f_{\mathrm{init}}([\overline{\bm G}^{(0)},\overline{\bm C},\bm h_{\mathrm L}]),
\label{eq:init}
\end{equation}
where bars denote masked means. A head predicts phase offsets from a fixed $4\times4$ torus grid and initial weight logits, placing component centers through pooled context without candidate assignments.

\subsection{Shared Geometry--Component Refinement}
Each round updates geometry from the current components, then refines the components from the refreshed features. Component $m$ carries latent state $\bm q_m$, paired phases $\bm\phi_m=(\phi_{m,\mathrm A},\phi_{m,\mathrm D})$ and logit $a_m$. At round $r$, we encode
\begin{align}
\bm z_m^{(r)}&=[\sin\bm\phi_m^{(r)},\cos\bm\phi_m^{(r)},\tanh(a_m^{(r)}-\bar a^{(r)})],\nonumber\\
\bm u_m^{(r)}&=\LN(\bm q_m^{(r)}+\bm e_r+f_{\mathrm s}(\bm z_m^{(r)})),
\label{eq:state}
\end{align}
where $\bar a$ is the mean logit and $\bm e_r$ is a round embedding. Periodic features preserve continuity at the angular boundary. Geometry receives component feedback $\bm F=\Att(\LN(\bm G^{(r)}),\bm U^{(r)},\bm U^{(r)})$, with queries, keys and values in argument order. In parallel, $\mathcal M_{\mathrm G}$ aggregates edge-conditioned neighbor messages using sigmoid gates and normalizes by their sum clamped below at one. Channelwise gates $\bm\eta_{\mathrm G}\in(0,1)^d$ update the features as
\begin{align}
\widetilde{\bm G}&=\bm G^{(r)}+\bm\eta_{\mathrm G}\odot[\mathcal M_{\mathrm G}(\bm G^{(r)})+\bm F],\nonumber\\
\bm G^{(r+1)}&=\widetilde{\bm G}+\bm\eta_{\mathrm G}\odot f_{\mathrm G}(\widetilde{\bm G}).
\label{eq:geometry}
\end{align}
Here, $f_{\mathrm G}$ is a feedforward block, $\bm U^{(r)}$ collects normalized queries, and padding is masked after updating. A global reader attends to $[\bm G^{(r+1)},\bm C,\bm h_{\mathrm L}]$. A directional reader uses $B^t_{mn}=\beta(\bm d_{m,t}^{\mathsf T}\bm b_{n,t}-1)$ for $t\in\{\mathrm A,\mathrm D\}$, with learned strength $\beta=2\operatorname{sigmoid}(b)$. The unit direction $\bm d_{m,t}$ derived from $\bm\phi_m-\pi$ and normalized node bearing $\bm b_{n,t}$ share the local transmitter-to-receiver frame. DoA uses receiver bearings and DoD uses transmitter bearings. Since $B^t_{mn}\in[-2\beta,0]$, disagreement softly suppresses attention while the global reader accesses all valid conditions. A null node handles empty geometry. The reads enter a gated residual followed by gated component self-attention and a feedforward block. A shared head predicts $\Delta\bm\phi_m$ and $\Delta a_m$. Phases accumulate unconstrained increments, and updated logits are recentered to zero mean. Four applications share parameters and use distinct round embeddings.

The two readers provide complementary geometric context. The global reader relates a component to the complete graph, candidate set and link embedding. The directional reader emphasizes nodes compatible with its current endpoint bearings. Because component feedback precedes both reads, the retrieved features already reflect the current angular hypotheses. Each round thus updates both the proposed directions and the context used to evaluate them. Shared parameters apply the same refinement operation repeatedly, while round embeddings distinguish its successive stages.

\subsection{Paired Reconstruction and Learning}
\label{subsec:training}
A periodic nonnegative mixture reconstructs the RM from centers $\bm c_m=B(\bm\phi_m\bmod2\pi)/(2\pi)$ and weights $w_m=\exp(a_m)/\sum_n\exp(a_n)$. With $\delta_B(i,c)=((i-c+B/2)\bmod B)-B/2$, we obtain
\begin{align}
k(i;c)&=\frac{|\sinc(\delta_B(i,c)/14)|^{1.5}}
{\sum_{a=0}^{B-1}|\sinc(\delta_B(a,c)/14)|^{1.5}},\nonumber\\
Q_{ij}&=\sum_m w_m k(i;c_{m,\mathrm A})k(j;c_{m,\mathrm D}),
\label{eq:render}
\end{align}
where $\sinc(x)=\sin(\pi x)/(\pi x)$ and $\sinc(0)=1$. Peak normalization gives $\widehat P_{ij}=Q_{ij}/\max_{a,b}Q_{ab}$ and elementwise $\widehat R=10\log_{10}\max(\widehat P,10^{-4})$. Finite uniform arrays have sinc limits in directional-cosine coordinates~\cite{tse2005fundamentals}. These responses, joint receive--transmit representations~\cite{sayeed2002deconstructing} and the dataset kernel motivate the fixed empirical angular basis. The scale of 14 bins gives a $28^\circ$ center-to-first-zero distance, and exponent 1.5 controls the sidelobes. Both constants were fitted on training-map line-of-sight (LoS) spectra, then frozen for all maps and samples. Equation~\eqref{eq:render} ensures $Q_{ij}\geq0$ and $\sum_{i,j}Q_{ij}=1$, while wrapping enforces periodicity. Each matched outer product retains one component pair, whereas multiplying aggregated marginals creates up to $M^2$ pairings. Peak normalization preserves bin rankings, and selection uses the full surface to account for kernel overlap.

Each mixture weight applies to a complete angular pair as continuous centers move and their responses overlap on the discrete grid. The fixed basis supplies finite-width concentrations and oscillatory sidelobes, while learned centers and weights determine their placement and relative strength.

Training prioritizes dominant-pair selection while retaining weaker structure. Let $\mathcal A=\{R^\star\geq-1\}$ and let $\widetilde{\mathcal A}$ be its periodic square dilation by two bins. The ranking loss is
\begin{equation}
\mathcal L_{\mathrm{rank}}=\relu\big((\max_{\widetilde{\mathcal A}^{c}}\widehat R
-\max_{\mathcal A}\widehat R+0.5)/1.0\big),
\label{eq:rank}
\end{equation}
with constants in dB and zero loss for an empty competing set. Strong, extension and background regions satisfy $R^\star\geq-10$, $-20\leq R^\star<-10$ and $R^\star<-20$. Their losses are mean smooth-$L_1$ errors $\mathcal L_{\mathrm S}$ and $\mathcal L_{\mathrm E}$ on $(\widehat R-R^\star)/10$ with transition width $0.2$, and background mean $\mathcal L_{\mathrm N}$ of $\relu((\widehat R+20)/10)^2$. Means are computed per sample and set to zero for empty regions. The structural loss is $\mathcal L_{\mathrm{str}}=0.5\mathcal L_{\mathrm{rank}}+\mathcal L_{\mathrm S}+0.3\mathcal L_{\mathrm E}+0.1\mathcal L_{\mathrm N}$. For $T=10^{R^\star/10}$, a complementary power loss is
\begin{equation}
\mathcal L_{\mathrm{pow}}=\sum_\sigma\lambda_\sigma
\frac{\|\mathcal G_\sigma(\widehat P)-\mathcal G_\sigma(T)\|_F^2}
{\max(\|\mathcal G_\sigma(\widehat P)\|_F^2+\|\mathcal G_\sigma(T)\|_F^2,10^{-8})},
\label{eq:power}
\end{equation}
where normalized circular Gaussian smoothing $\mathcal G_\sigma$ uses standard deviations $(0,4,12)$ bins and weights $(0.75,0.15,0.10)$. The operator $\mathcal G_0$ is the identity, and smoothing applies only to the loss. With $\mathcal L_r=\mathcal L_{\mathrm{str}}^{(r)}+\mathcal L_{\mathrm{pow}}^{(r)}$, training minimizes the sample mean of $0.25\mathcal L_2+0.75\mathcal L_4$. Inference constructs the conditions once, performs four refinement rounds and reconstructs the final RM.

The loss terms connect spectrum reconstruction to the selection rule. Ranking promotes a near-peak direction over distant competitors, and the dilated region separates nearby angular alternatives from the competing set. Strong- and extension-region errors retain the shape of useful responses, while the background term suppresses spurious high-power predictions. The unsmoothed power term receives the largest weight, and its smoothed companions compare broader angular structure. Intermediate supervision at Round 2 and final supervision at Round 4 apply the same objective to successive stages of the shared refinement process.

\section{Performance Evaluation}
\label{sec:results}
\subsection{Experimental Setting}
The simulated dataset constructs joint angular RMs from a MIMO channel model. The split contains 400,000 training, 50,000 validation and 50,000 test links from maps 0--9. The main comparison, refinement, ablations and Top-$K$ evaluation share the test set, with 5,000 links per map. Every method predicts a $180\times180$ RM with $2^\circ$ bins from the building layout and endpoint positions. RadioDiff~\cite{wang_radiodiff_2024}, RadioUNet~\cite{levie_radiounet_2020}, RME-GAN~\cite{zhang_rme-gan_2022} and LT-GFM~\cite{jia_radioflow_2025} receive building rasters and endpoint markers. RadioUNet uses its second-stage output. Sampling-free RME-GAN replaces sparse observations with a receiver marker and omits the observation-dependent spatial-template loss. RMAngle uses four recurrent updates, with all readouts from one checkpoint. For map transfer, every method is retrained on maps 0--7 and evaluated on all 100,000 links from maps 8 and 9. Validation and normalization use training maps only.

Circular endpoint errors are $\Delta_t=\min(|\hat\theta_t-\theta_t^\star|,360^\circ-|\hat\theta_t-\theta_t^\star|)$ for $t\in\{\mathrm A,\mathrm D\}$, and the mean joint error is $E_\theta=\mathbb E[(\Delta_{\mathrm A}^2+\Delta_{\mathrm D}^2)^{1/2}]$. From stored ground-truth RMs, uncapped selection loss is $L=\max_{i,j}G_{ij}-G_{\hat i\hat j}$ in dB. Its upper tail is summarized by $P_q=Q_{q/100}(L)$ for $q\in\{90,95,99\}$. Comparisons use the strongest baseline per metric, Round 1 for refinement, and the stronger ablation for conditioning. For reference $b$ and proposed value $o$, angle-error reduction is $100(b-o)/b$, and loss reduction is $b-o$ in dB. Field received signal strength (RSS) and signal-to-noise ratio (SNR) gains are absolute dB differences. Rankings use unrounded values.

\subsection{Performance Comparison}
Table~\ref{tab:comparison} compares top-1 angle error and selection loss alongside Top-\(K\) rate loss on the same 50,000 test links. RMAngle achieves the lowest joint peak-angle error and selection-loss percentiles among the five methods. Relative to RadioDiff, it reduces $E_\theta$ from $36.89^\circ$ to $18.88^\circ$ (48.8\%) and lowers $P_{90}$, $P_{95}$ and $P_{99}$ by 17.63, 15.75 and 14.75 dB, respectively. For a shortlist $\mathcal C_K$ containing the $K$ highest-power predicted bin pairs under raster-order tie breaking, its best ground-truth entry gives $L_K=\max_{i,j}G_{ij}-\max_{(i,j)\in\mathcal C_K}G_{ij}$. At 10 dB oracle SNR, the estimated rate loss is $\Delta R_K=\mathbb E[\log_2(11)-\log_2(1+10\cdot10^{-L_K/10})]$ bit/s/Hz. This evaluates the best shortlisted pair before probing overhead. Relative to RadioDiff, RMAngle reduces $\Delta R_K$ by 69.6\%, 70.7\% and 71.4\% for $K=1,3,5$, respectively; increasing $K$ from one to five lowers its loss from 0.41 to 0.36 bit/s/Hz. Equations~\eqref{eq:prob-f} and~\eqref{eq:prob-v} map selected bins to hardware codebooks.
\begin{table}[t]
\centering
\caption{Prediction and rate-loss comparison on 50,000 test links.}
\label{tab:comparison}
\label{tab:topk-rate}
\scriptsize
\renewcommand{\arraystretch}{1.08}
\setlength{\tabcolsep}{2pt}
\begin{tabular}{@{}lrrrr|rrr@{}}
\toprule
 & \multicolumn{4}{c|}{Angle error and selection loss} & \multicolumn{3}{c}{Top-$K$ rate loss} \\
Method & $E_\theta\!\downarrow$ & $P_{90}\!\downarrow$ & $P_{95}\!\downarrow$ & $P_{99}\!\downarrow$ & $\Delta R_1\!\downarrow$ & $\Delta R_3\!\downarrow$ & $\Delta R_5\!\downarrow$ \\
 & (deg) & (dB) & (dB) & (dB) & \multicolumn{3}{c}{(bit/s/Hz)} \\
\midrule
RadioDiff~\cite{wang_radiodiff_2024} & \SecondValue{36.89} & \SecondValue{23.75} & \SecondValue{29.75} & \SecondValue{43.63} & \SecondValue{1.35} & \SecondValue{1.29} & \SecondValue{1.25} \\
RadioUNet~\cite{levie_radiounet_2020} & 95.26 & 45.38 & 51.00 & 61.25 & 2.78 & 2.71 & 2.67 \\
RME-GAN~\cite{zhang_rme-gan_2022} & 138.61 & 53.13 & 57.63 & 67.88 & 3.39 & 3.38 & 3.37 \\
LT-GFM~\cite{jia_radioflow_2025} & 132.88 & 52.81 & 57.50 & 66.63 & 3.31 & 3.29 & 3.27 \\
\rowcolor{ProposedShade} \textbf{RMAngle} & \BestValue{18.88} & \BestValue{6.13} & \BestValue{14.00} & \BestValue{28.88} & \BestValue{0.41} & \BestValue{0.38} & \BestValue{0.36} \\
\midrule
\rowcolor{black!5} Improvement & \GainValue{48.8\%} & \GainValue{17.63} & \GainValue{15.75} & \GainValue{14.75} & \GainValue{69.6\%} & \GainValue{70.7\%} & \GainValue{71.4\%} \\
\bottomrule
\end{tabular}
\end{table}

\begin{figure}[t]
\centering
\includegraphics[width=\columnwidth]{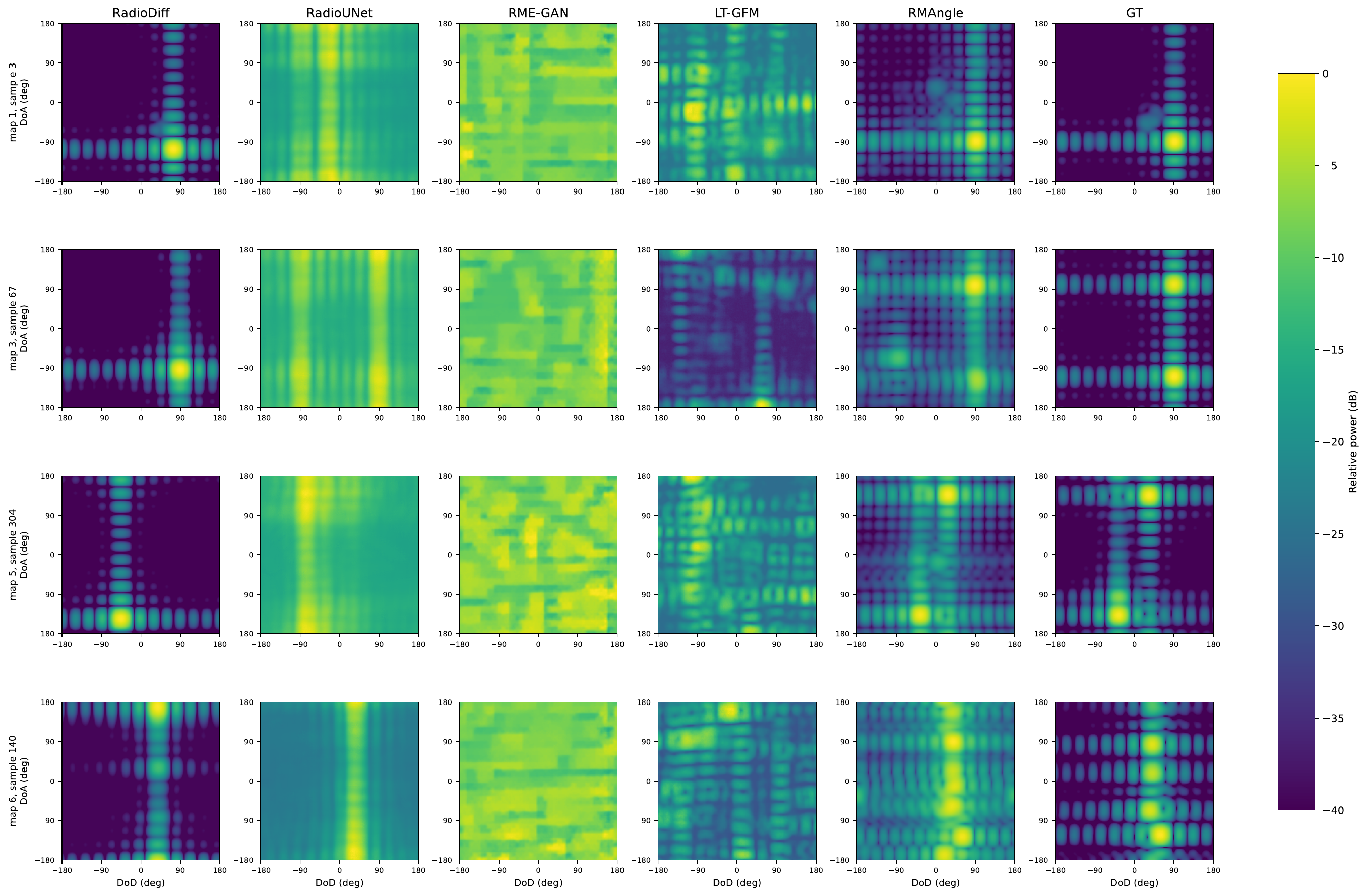}
\caption{Joint angular RM predictions for four test links.}
\label{fig:RM-comparison}
\end{figure}

\begin{figure}[t]
\centering
\includegraphics[width=.96\columnwidth]{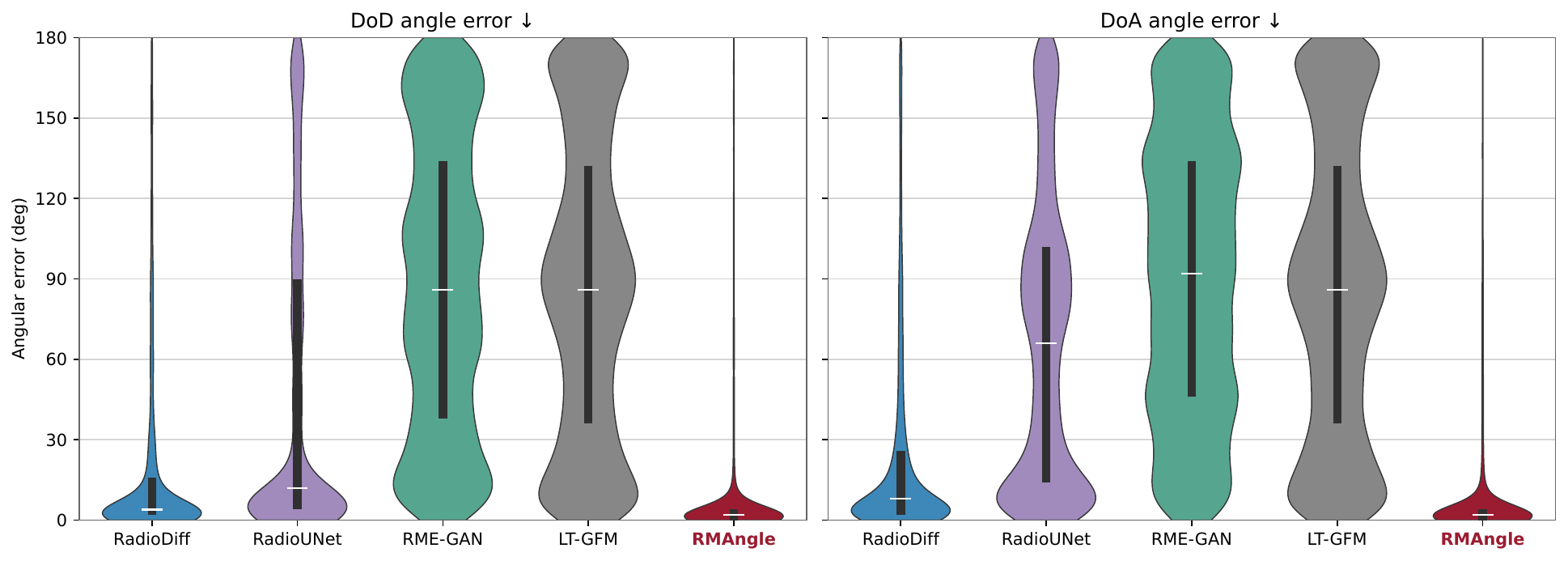}
\caption{DoD and DoA peak-angle errors on 50,000 test links.}
\label{fig:peak-angle-distribution}
\end{figure}

Figure~\ref{fig:RM-comparison} shows four test links on common $-180^\circ$ to $180^\circ$ angle axes and a $-40$ to $0$ dB relative-power scale. In the link dominated by one dominant peak, RMAngle concentrates power near the ground-truth DoD–DoA pair. In the multi-peak examples, it retains distinct high-power regions near several ground-truth peaks, while several baselines show diffuse responses or miss peaks. Fig.~\ref{fig:peak-angle-distribution} shows $2^\circ$ median errors at both endpoints, compared with $4^\circ$ DoD and $8^\circ$ DoA medians for RadioDiff. RMAngle's interquartile range is $0^\circ$--$4^\circ$ on both axes, versus $2^\circ$--$16^\circ$ and $2^\circ$--$26^\circ$. White ticks denote medians and dark bars denote interquartile ranges.

\begin{figure}[t]
\centering
\includegraphics[width=\columnwidth]{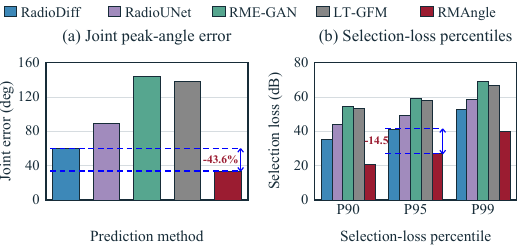}
\caption{Beam pair selection on 100,000 links in unseen maps.}
\label{fig:generalization}
\end{figure}

Figure~\ref{fig:generalization} shows on 100,000 links in unseen maps that RMAngle reduces $E_\theta$ from RadioDiff's $59.78^\circ$ to $33.72^\circ$ (43.6\%) and lowers $P_{95}$ by 14.50 dB. The comparison also holds when complete layouts are excluded from training. Its $P_{99}$ is 39.88 dB, compared with 52.50 dB for RadioDiff.

\begin{figure}[t]
\centering
\includegraphics[width=\columnwidth]{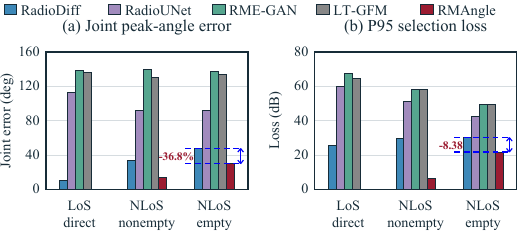}
\caption{Joint angle error and $P_{95}$ selection loss by candidate availability on test links.}
\label{fig:candidate-groups}
\end{figure}

Figure~\ref{fig:candidate-groups} shows that RMAngle has the lowest $E_\theta$ and $P_{95}$ in every candidate-availability group. The original test set comprises 6,793 LoS links with direct candidates, 22,267 non-line-of-sight (NLoS) links with nonempty candidate sets and 20,940 NLoS links with empty sets. Its mean joint errors are $0.73^\circ$, $13.79^\circ$ and $30.17^\circ$, compared with RadioDiff's $11.37^\circ$, $34.46^\circ$ and $47.77^\circ$. Direct path candidates provide directional cues for LoS links, and reflection and corner path candidates do so for NLoS links with nonempty candidate sets. When the candidate set is empty, the model uses graph and endpoint features. Together with the results on unseen maps, these groupwise gains show that the method remains effective across links and layouts with different candidate information.

\begin{figure}[t]
\centering
\includegraphics[width=0.95\columnwidth]{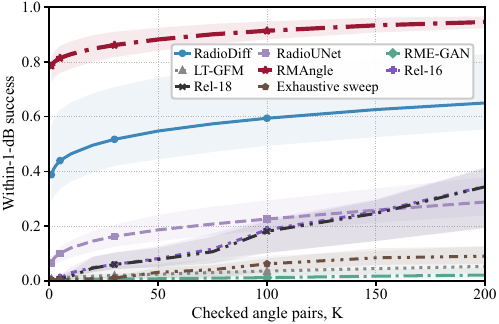}
\caption{Within-1-dB beam-search success by number of checked pairs on 50,000 test links. Shaded regions show the range of map-wise success rates.}
\label{fig:search-budget}
\end{figure}

Figure~\ref{fig:search-budget} reports the fraction of links with a checked DoD--DoA pair within 1 dB of the ground-truth maximum. We replay ranked searches on the same 50,000 test RMs, comparing five learned methods, two adapted searches inspired by Rel-16 beam reporting~\cite{3gpp_ts38214_rel16} and Rel-18 multi-receiver sweeping~\cite{3gpp_tr21918_rel18}, and a fixed-order exhaustive sweep. At 100 checked pairs, RMAngle reaches 91.42\% success, compared with at most 18.62\% for the release-inspired searches and 6.15\% for fixed-order sweeping. Ranking the predicted RM therefore concentrates high-power pairs near the start of the search. The higher success rate indicates that RMAngle provides a more effective ranking of DoD–DoA pairs, allowing near optimal directions to be identified with a limited search budget.

\subsection{Ablation Study}
\begin{figure}[t]
\centering
\includegraphics[width=\columnwidth]{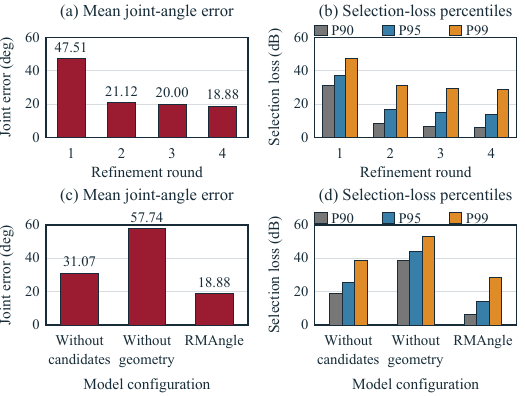}
\caption{Recurrent refinement (a,b) and conditioning ablations (c,d) on 50,000 links.}
\label{fig:refinement-ablation}
\end{figure}

Figure~\ref{fig:refinement-ablation} evaluates the effects of recurrent refinement and geometric conditioning. From Round 1 to Round 4, $E_\theta$ falls from $47.51^\circ$ to $18.88^\circ$ (60.3\%), while $P_{95}$ falls from 37.50 to 14.00 dB; all readouts share one checkpoint and link set. The candidate ablation retains global endpoint features, whereas the geometry ablation masks building nodes and edges but retains derived candidates. Against the stronger ablation without candidates, RMAngle reduces $E_\theta$ by 39.2\% and $P_{95}$ by 11.38 dB, supporting complementary roles for graph context and candidate paths.

\subsection{Real-World Measurements}
\begin{figure}[!ht]
\centering
\includegraphics[width=0.45\columnwidth]{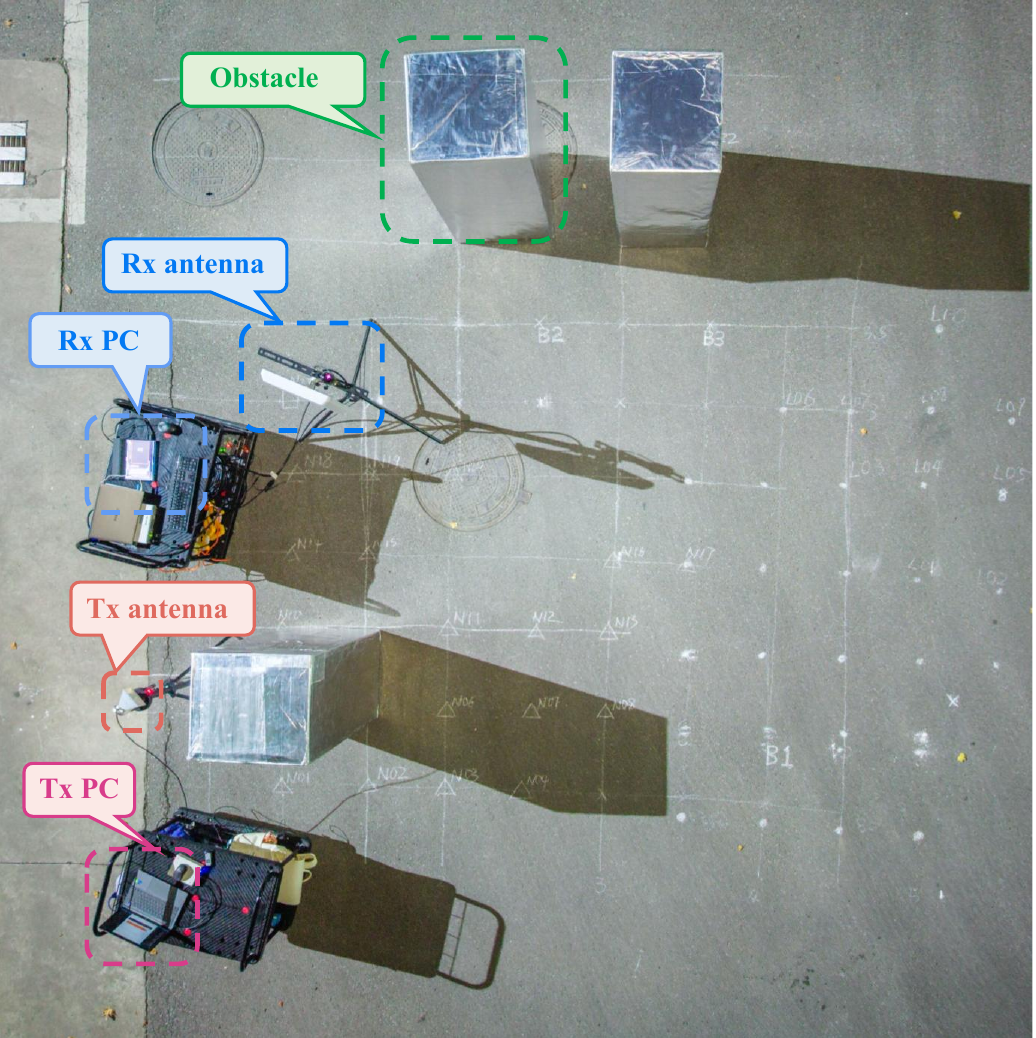}\hspace{.04\columnwidth}
\includegraphics[width=0.45\columnwidth]{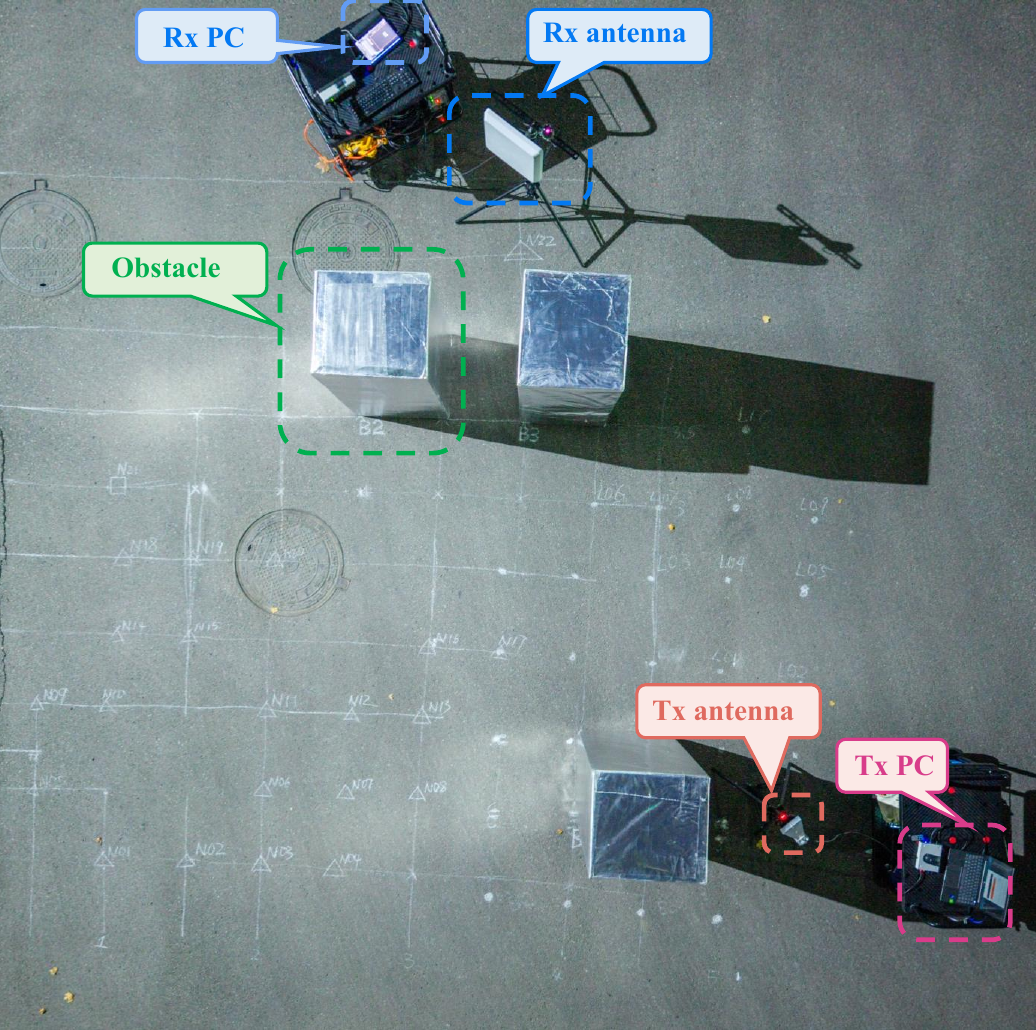}
\caption{Measurement layouts for Maps 1 and 2, from left to right.}
\label{fig:field-layouts}
\end{figure}
\begin{figure}[!ht]
\centering
\includegraphics[width=\columnwidth]{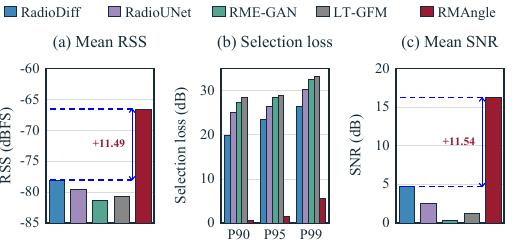}
\caption{Beam pair selection on 64 real-world measured links.}
\label{fig:field-selection}
\end{figure}

Field experiments test the predicted directions through mechanical antenna alignment. Figure~\ref{fig:field-layouts} shows two obstacle layouts in a $6\,\mathrm{m}\times6\,\mathrm{m}$ outdoor area. The platform uses Universal Software Radio Peripheral (USRP) X310 and B210 devices, with a UBX-160 daughterboard on the X310, at 5.8 GHz. The transmitter horn and receiver panel antennas have horizontal beamwidths of approximately $44^\circ$ and $10^\circ$. With inputs adapted to the field setup under the same criterion for all methods, each method selects one departure and arrival pair per link, and the antennas are aligned accordingly. The two layouts contain 32 links each. This procedure applies the predicted angular pairs to the same transmit and receive hardware and records the resulting physical link quality.

For measured RSS $r_{\ell,m}$ in dBFS, let $r_\ell^{(5)}$ be the strongest of the five method-selected pairs. Field loss is $L_{\ell,m}^{\mathrm F}=r_\ell^{(5)}-r_{\ell,m}$, with percentiles $P_{q,\mathrm F}=Q_{q/100}(L^{\mathrm F})$ for $q\in\{90,95,99\}$. This reference compares all methods against the best measured choice at each link. RMAngle achieves the highest mean RSS and SNR and the lowest loss percentiles in Fig.~\ref{fig:field-selection}. Its mean RSS is $-66.53$ dBFS, $P_{95,\mathrm F}$ is 1.44 dB, and mean SNR is 16.23 dB. RMAngle’s mean RSS and SNR exceed RadioDiff by 11.49 dB and 11.54 dB, respectively. The received-power and SNR gains connect the joint direction predictions to improved alignment under the measured propagation conditions.
RSS measures the received response after alignment, SNR relates it to noise, and loss percentiles describe consistency across links. Their combined improvement supports stronger received signals and effective beam-pair alignment across the measured links.

\section{Conclusion}
\label{sec:conclusion}
RMAngle predicts paired transmit and receive directions from geometry through a joint angular RM. Reciprocal refinement combines candidate guidance with freely positioned components, and periodic nonnegative reconstruction preserves their angular association. Ray-traced evaluations show accurate selection, transfer to unseen maps and efficient ranked search, while field measurements demonstrate higher RSS and SNR than the compared methods. These results connect geometry-based angular inference to practical beam alignment.

\bibliographystyle{IEEEtran}
\bibliography{references}
\end{document}